\documentclass[smallextended]{svjour3}
\usepackage{graphicx,amsmath,amssymb,url,cite}
\usepackage[colorlinks=true,citecolor=blue]{hyperref}
\providecommand\journalname[1]{}

\providecommand\doi[1]{doi:#1}

\begin{document}

\title{WSA forecast of near-Earth solar wind characteristics from observed coronal hole data}
\author{G.~V.~Rudenko}
\institute{G.~V.~Rudenko \at Institute of Solar-Terrestrial Physics SB RAS, Lermontov St.\ 126A, Irkutsk 664033, Russia\\ \email{rud@iszf.irk.ru}}

\begin{abstract}
A new method for forecasting the characteristics of the near-Earth solar wind is proposed, based on a special approach to constructing data on the radial component of the solar magnetic 
field at the photosphere surface from observed coronal hole data and the scheme for calculating the near-Earth solar wind characteristics from data on the radial component of the solar 
magnetic field  at the photosphere surface (the WSA, Wang-Sheeley-Arge). The method gives a good correspondence between the location of the calculated open field and the location of 
observed coronal holes.  Thus, the proposed method changes the basis of the WSA forecast, in which the observed photospheric magnetic field was previously used as input data. Possible 
variants of constructing input data from observed coronal hole data are discussed. 
Results are presented of testing the proposed method for the period of the 2019 solar activity minimum, showing its advantage, in correlation characteristics, over the traditional 
method WSA. The data source used is the Internet resource Coronal hole coordinates from the CHIMERA segmentation available at SolarMonitor, https://www.solarmonitor.org, accessed 21 December 2026; 
the results of solar wind characteristic calculations presented are of interest from the standpoint of verifying the data of the source used. Calculations for the 2019 solar minimum demonstrated that 
the calculated solar wind speed exceeds the observed one, as is typical for the WSA for solar activity minima, even when using the coronal hole location data which refutes the hypothesis (Wang \& Sheeley (2025)) 
that the overestimated solar wind speed results from overestimating coronal hole areas extrapolated from photospheric magnetograms. To eliminate solar wind speed overestimation, an automatic adaptation method 
is proposed and tested for a WSA parameter linking wind speed to the source-surface magnetic field
\end{abstract}
\maketitle

\section{Introduction}

The best known forecast of quiet solar wind parameters still in use relies on the so-called WSA model (Wang--Sheeley--Arge) (Wang and Sheeley, 1990; Arge and Pizzo, 2000; Arge et al., 2003; Arge et al., 2004). As input data, the WSA model uses synoptic maps of the photospheric magnetic field, usually produced from ground-based or satellite magnetograph data, such as Wilcox Solar Observatory (WSO), the combined network of magnetographs GONG, Kislovodsk magnetograph STOP and the satellite SDO/HMI. As is known, in different observation periods WSA does not always satisfactorily reflect the dynamics of the near-Earth solar wind speed. In addition, according to the paper Wang \& Sheeley (2025), analyzing cycles 21-25, the WSA PFSS extrapolation tends to predict too much fast wind near activity minima. The cause, in their opinion, is the overestimated areal extent of coronal holes and (or) the degree of distortion of the heliospheric current sheet.

In this paper we present the first comparative test of a new forecast method in which the WSA model receives, instead of a traditional synoptic magnetogram, an artificial magnetic field built only from the outlines of the boundaries of observed coronal holes. The field is prescribed such that after extrapolation, the photospheric open-field regions lie entirely within the boundaries of observed coronal holes. If, in addition, we use the field direction information from real magnetograms to determine the field sign in each particular hole, then we can forecast the magnetic field at the Earth's orbit in addition to the speed.

The boundaries and physical parameters of the coronal holes (centroid coordinates, areas, and magnetic field properties) were obtained from the CHIMERA metadata files (arm\_ch\_location\_*.txt and arm\_ch\_summary\_*.txt; Garton et al., 2018) available in the SolarMonitor.org archive (Gallagher et al., 2002; SolarMonitor Data Archive) (hereafter - CHLOC). This paper compares the results of the proposed new WSA forecast for 2019 with the results of the paper by Berezin, Tlatov (2020). The choice of Berezin, Tlatov (2020) is that their results fall within the operating period of the CHLOC Internet resource (end of 2018 to the present).

The aim of the study, besides the first presentation of the new solar wind forecast method, is to compare forecast results obtained with different WSA model input data and to optimize the model parameters.

\section{Method for calculating the characteristics of the solar wind at the Earth's orbit from observed coronal holes}

As formulated above, the proposed new method for calculating the solar wind speed at the Earth's orbit from observed coronal holes follows the method for calculating this quantity proposed by Wang--Sheeley--Arge (Wang and Sheeley, 1990; Arge and Pizzo, 2000; Arge et al., 2003; Arge et al., 2004), the WSA method.

The new element is the way of constructing the WSA method input data, which are data on the radial magnetic field component at the photosphere surface. In choosing it, the goal was to use observed coronal hole data to more accurately reflect their position and shape on the photosphere surface than does their determination via PFSS extrapolation (Altschuler \& Newkirk, 1969; Schatten et al., 1969; Hoeksema, 1984; Wang and Sheeley, 1992), which could be expected to improve the forecasts of solar wind characteristics.

The basic idea of the proposed way of constructing input data is to replace the radial photospheric component $B_{r}$, computed from longitudinal field magnetograms (Babcock, 1953; Pietarila et al., 2013), by a model radial photospheric component $B_{r} $(Wang and Sheeley, 1992), that has nonzero values only inside the boundaries of observed coronal holes. Such a choice of input data guarantees that, as a result of potential extrapolation from these data, there will be no open field lines outside observed coronal holes, i.e., it ensures the absence of extra open-field regions. The good correspondence between the locations of observed and computed coronal holes in the proposed method is taken as the basis for improving the forecast of solar wind characteristics by this method compared with the traditional forecast, which determines coronal hole positions from the observed magnetic field. As is known, determining coronal hole positions from magnetic field data frequently shows a mismatch between computed and observed holes.

Consider the three possible variants of model boundary conditions at the photosphere (BC), shown in Fig. 1a, b, c.

\begin{figure}[t]
\centering\includegraphics[width=\textwidth]{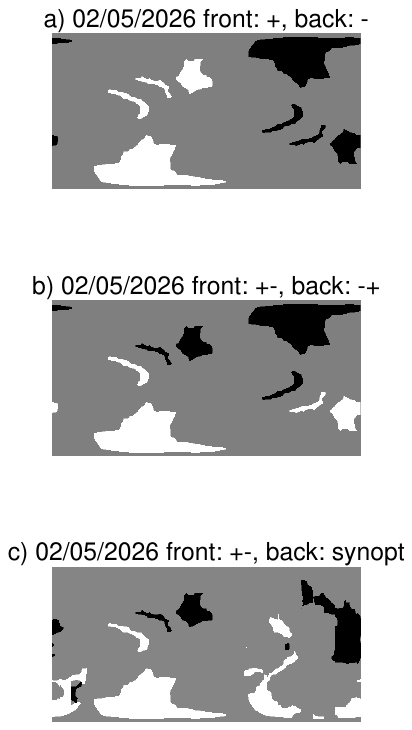}
\caption{white - $B_{r}$=1, black - $B_{r}$= or -1, grey - $B_{r}$=0}
\end{figure}

Fig. 1a - the first variant BCI: on the visible part of the Sun, in the regions of observed coronal holes (\url{https://solarmonitor.org/data/2026/05/02/meta/arm\_ch\_location\_20260502.txt}), shown in white, we assume, independently of the observed magnetic field sign, that $B_{r}=1$. To ensure the absence of a monopole component of the magnetic field, we assume that on the far side of the Sun there exists a magnetic configuration obtained by centrally symmetric reflection of the configuration shown on the visible side, with inversion of the sign of $B_{r}$; regions with $B_{r}=-1$ are shown in black. Grey marks (in all figures) the regions outside coronal holes; in them $B_{r}=0$.

Fig. 1b - the second variant BCII: on the visible part of the Sun, observed coronal holes with the magnetic field directed away from the Sun are given the value $B_{r}=$1, those with the opposite magnetic field direction - $B_{r}=$-1; the magnetic configuration on the far side is obtained, as for BCI, by centrally symmetric reflection with inversion of the sign of $B_{r} $with respect to the configuration on the visible side. Regions with $B_{r}=1$ and with $B_{r}=-1$ are shown in white and black, respectively. The same Internet resource used for determining coronal hole positions was used as the source of information on the magnetic field direction - \url{https://solarmonitor.org/data/2026/05/02/meta/arm\_ch\_summary\_20260502.txt}.

Fig. 1c - the third variant BCIII: on the visible side the same magnetic configuration is used as for BCII, while the far side is prescribed by a synoptic map built from the temporally preceding maps of the second variant. As in the other figures, regions with $B_{r}=1$ and with $B_{r}=-1$ are shown in white and black, respectively. In all coronal holes with the magnetic field directed away from the Sun we set $B_{r}=1$, and the value of $B_{r}$ for coronal holes with the opposite direction is chosen so as to exclude the monopole component of the field; it turns out close to -1. As will be demonstrated below, for boundary conditions of the 1b and 1c type a forecast of not only the speed but also of the near-Earth magnetic field is possible.

Note that a variant of constructing model BCs at the photosphere was also considered, in which the visible side of the Sun has the observed coronal hole structure without regard to the magnetic field direction, and on the far side of the Sun the magnetic field is set to 0. Such BCs correspond to a complete match of observed and computed coronal holes. The calculations showed that even this crude variant, with the monopole component not removed in the potential extrapolation procedure, gives quite acceptable results. From this fact it apparently follows that correct positioning of coronal holes is a highly significant factor in calculating solar wind characteristics.

Based on the first variant BCI (Fig. 1a) a webpage (\url{https://seismocorona.iszf.irk.ru/rudenko-forecast/predict2.php}) of daily forecasts of the solar wind speed at the Earth's orbit has been running in test mode since 2024. At the time of writing this article, the Internet resource CHLOC is not working (possibly temporarily; a similar outage was also observed in the last month of 2024).

The variants with BCII and BCIII were tested recently. They showed a substantial improvement of the solar wind speed forecast compared with the BCI - as is clearly seen in the example calculations shown in Fig. 2.

\begin{figure}[t]
\centering\includegraphics[width=\textwidth]{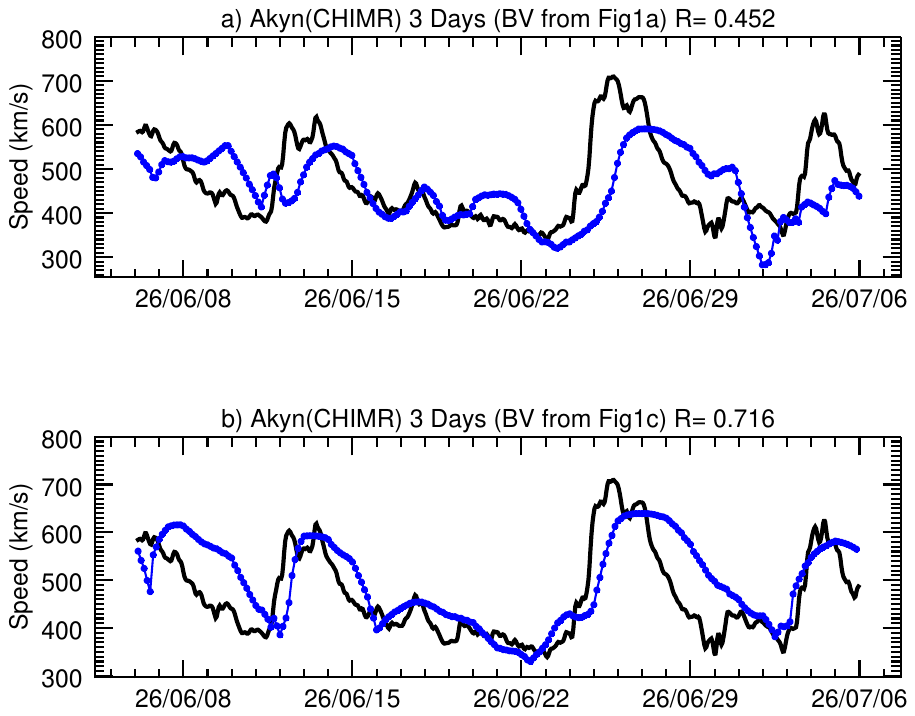}
\caption{a) calculations for the first BC variant, b) - for the third}
\end{figure}

In Fig. 2a - the variant with BCI, Fig. 2b - the variant with BCIII. A substantial improvement is observed in the agreement of the calculated solar wind speed results with the observed ones, both in visual comparison and in quantitative terms. The Pearson correlation coefficients obtained are $r$ =0.452 for the variant with BCI and $r$ =0.716 for the variant with BCIII. As for the variant with BCII, the calculations showed that it yields intermediate-quality results, which are not presented here. Further, only the BCIII variant of the Fig. 1c type will be considered.

Note that comparing the solar wind characteristics calculated by the proposed method with the observed ones can serve as a kind of independent validation of the observed coronal hole data. The resource CHLOC apparently makes mistakes occasionally - this is visible even in the synoptic part of the coronal hole map shown: regions of opposite sign stick together, which can be taken as a reliable sign of error (Fig. 1c). We cannot be fully sure that the observed coronal hole data neither lose nor gain area relative to the real ones; however, one may assume that the good quality of the solar wind parameter calculations by the proposed method is directly related to the sufficiently good quality of the observed coronal hole data CHLOC.

\section{Comparative Analysis}

In this section we assess the capabilities of the proposed method for forecasting solar wind characteristics at the Earth's orbit. To study the quality of the solar wind speed forecast based on the new method, we will use the results of the paper Berezin, Tlatov (2020). We consider only the results of Berezin, Tlatov (2020) that refer to 2019 (Fig. 3 of Berezin, Tlatov (2020) (Fig. 3BT), since the other results of Berezin, Tlatov (2020) refer to the period before the start of operation of CHLOC. To be able to compare the results of this method with the results obtained using magnetic field data, we performed calculations analogous to Berezin, Tlatov (2020).

\begin{figure}[t]
\centering\includegraphics[width=\textwidth]{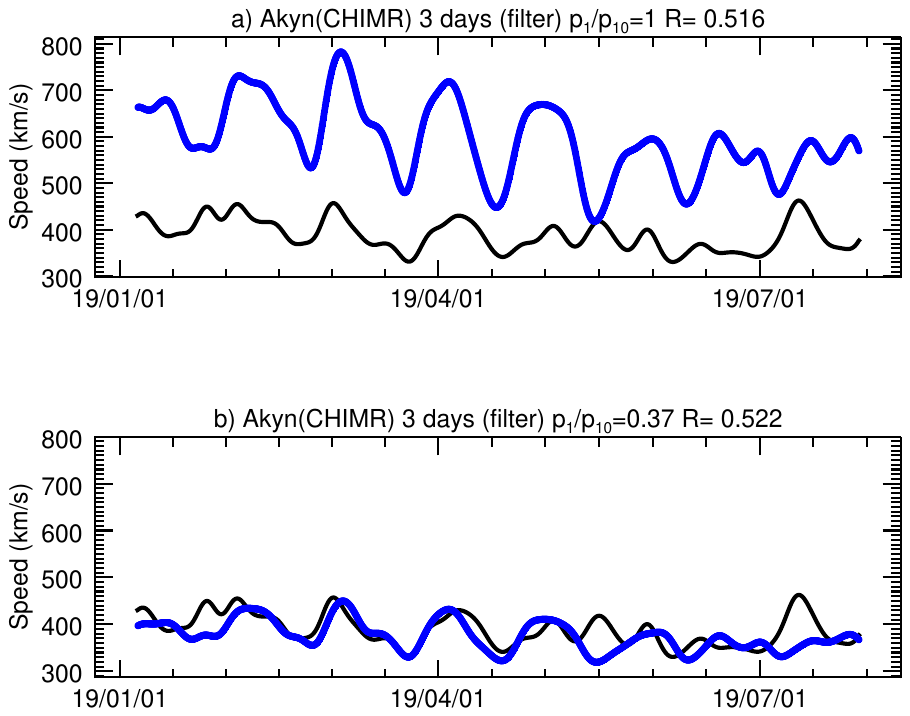}
\caption{Forecast filtered time profiles of the calculated (blue) and observed (ACE, black) solar wind speed, Pearson characteristics from top to bottom - without correction ($p_{1}/p_{10}$=1), R=0.516; with correction ($p_{1}/p_{10}$=0.37), R=0.522.}
\end{figure}

Fig. 3 presents the results of the calculations by the new method, with their presentation matched as closely as possible to the presentation of the results of Berezin, Tlatov (2020). These are the same quantities as in Fig. 3BT Berezin, Tlatov (2020) for the two forecasts based on magnetogram data -- HMI(WSA) and STOP(WSA). Let us first discuss the upper plots of Fig. 3 and Fig. 3BT. The good similarity between them can already be taken as evidence in favor of a certain viability of the new method. In the Pearson correlation coefficient $R$ the results in Fig. 3 hold the leading position - 0.516 against HMI - 0.296 and STOP - 0.497 (Fig. 3BT).

It is interesting that, both for the calculations based on magnetograms and for those based on coronal holes CHLOC there is a substantial excess of the predicted speed over the observed one. It is well known that WSA method based on magnetic data overestimates the solar wind speed during solar activity minima (McGregor et al., 2008; Wang \& Sheeley, 2025; Kumar et al., 2025), and there is a hypothesis to explain it. It assumes an overestimated coronal hole area when observed magnetic data are used as BC (Wang \& Sheeley (2025). Our method should not produce excess coronal hole area, so its results do not support such a hypothesis, and the cause of the inflated solar wind speed must apparently be something else.

The lower plots of Fig. 3BT and Fig. 3 present the results of calculations with a corrected link of the solar wind speed to the parameters of the extrapolated magnetic field at the source surface at 2.5 solar radii:

\begin{equation}\label{eq1}
V=V_{0}+\frac{p_{1}}{\left( 1+f_{s} \right)^{\alpha }}\left[ p_{2}-p_{3}\exp\left( 1-\left(\frac{\Theta _{b}}{\Theta_{0}}\right)^{\beta } \right) \right]^{\gamma }
\end{equation}

Here, $f_{s}$ and $\Theta_{b}$ - are the magnetic field parameters, the remaining quantities are constants. The plots in the lower panels of Fig. 3b and Fig. 3BT were obtained using, both in Berezin, Tlatov (2020) and in the present work, a parameter tuned for the considered calculation period (corresponding to the solar activity minimum): $p_{1}$. The tuning used the relative quantity $p_{1}/p_{10}$, where $p_{10}$ is the value of $p_{1}$ in the period of declining solar activity, when the calculated solar wind speed practically does not exceed the observed one. This quantity was found from the condition that the difference of the mean computed and observed solar wind speeds over the whole time interval equals zero (in Berezin, Tlatov (2020) the tuning of $p_{1}$ is not described). At the found value of the parameter $p_{1}/p_{10}$ =0.37 the Pearson correlation coefficient reached its maximum value 0.522, whereas HMI - 0.378 and STOP - 0.520 (Fig. 3BT). It should be noted, given the property of the Pearson correlation to be independent of the means of the compared data, that in all results, both of the present work and of Berezin, Tlatov (2020), a clear improvement is traceable as a result of tuning $p_{1}$ in the correlation of the computed and observed data, not merely a downward shift of the graphs.

For completeness, Fig. 4 presents the results, absent in Berezin, Tlatov (2020) of the comparison of unfiltered values of the computed and observed solar wind speeds. The above value of $p_{1}/p_{10}$ = 0.37 was found precisely from such data (without a smoothing filter). In this case the results without correction (i.e., at $p_{1}=p_{10}$, upper plot) and with correction ($p_{1}/p_{10}$=0.37, lower plot) naturally give lower correlation coefficients R, but the forecast improvement produced by the correction of $p_{1}$ is also clearly traceable: at $p_{1}=p_{10}$ the value obtained is R=0.269, and at $ p_{1}/p_{10}$=0.37 the value obtained is R=0.354.

\begin{figure}[t]
\centering\includegraphics[width=\textwidth]{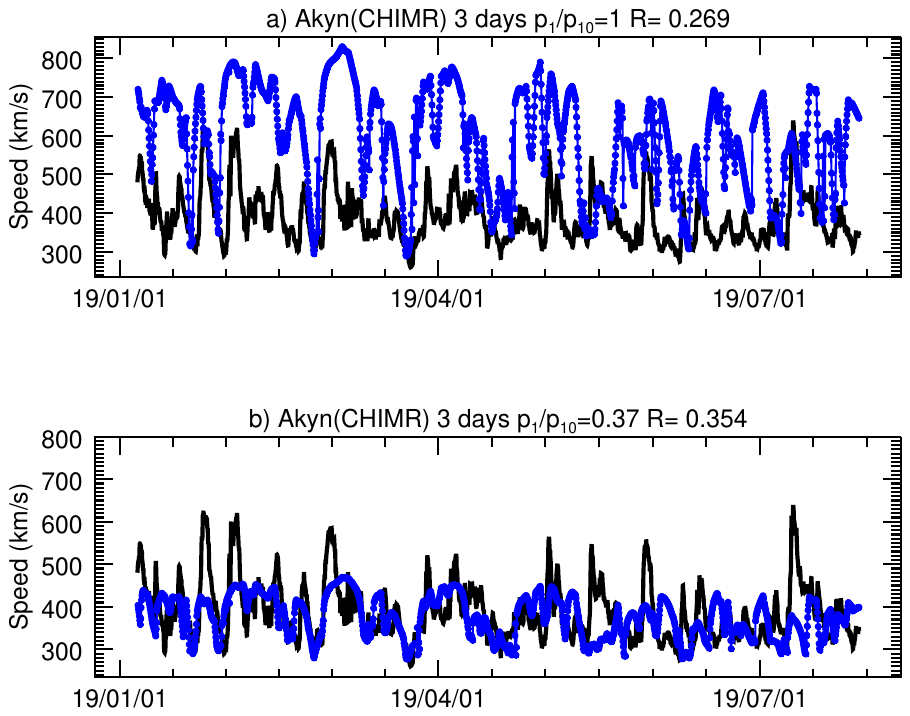}
\caption{Forecast unfiltered time profiles of the calculated (blue) and observed (ACE, black) solar wind speed, Pearson characteristics from top to bottom - without correction ($p_{1}/p_{10}$=1), R=0.269; with correction ($p_{1}/p_{10}$=0.37), R=0.354.}
\end{figure}

We will demonstrate that a simple, compared, for instance, with the more lengthy search for the integral minimum of the discrepancy between computed and observed solar wind speed values (e.g., by an algorithm similar to Nelder \& Mead (1965), way of automatically correcting the coefficient $p_{1}$ is possible. Analysis of the behavior of the function

\begin{equation}\label{eq2}
F\left( p_{1} \right)=\overline{v}_{calc}\left( p_{1} \right)-\overline{v}_{ACE}\left( p_{1} \right)
\end{equation}

revealed that its dependence on the argument $p_{1}$ is close to linear. Thus, treating $F\left( p_{1} \right) $as a linear function, from only two of its values (e.g., $p_{1}=1.1p_{0}$ and $p_{1}= 0.1p_{0}$) it is easy to compute the root of the equation $F\left( p_{1} \right)=0$ , given by equation (2). Computing $F\left( p_{1} \right)$ according to (2) for the running means $v_{calc}\left( p_{1} \right), v_{ACE}\left( p_{1} \right)$ with a window of 14.5 days relative to the current forecast time, shifting left along the time axis by the corresponding width of the averaging window (so as not to use information that is unknown to us in a real forecast), we determine the current parameter $p_{1}\left( t \right)$. Fig. 5 shows that this method of automatic correction of $p_{1} $ demonstrates the expected results.

\begin{figure}[t]
\centering\includegraphics[width=\textwidth]{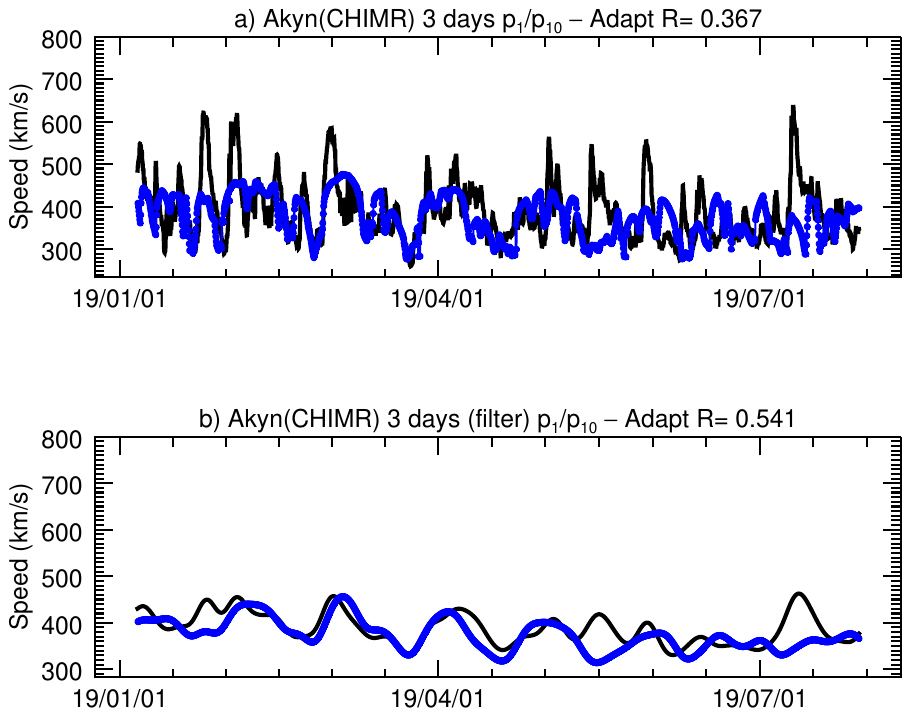}
\caption{Forecast adaptive time profiles of the calculated (blue) and observed (ACE, black) solar wind speed, Pearson characteristics from top to bottom - unfiltered, R=0.367; filtered, R=0.541.}
\end{figure}

Comparing Fig. 5 with the lower plots of Figs. 4 and 3, we see no essential difference, yet the calculation of correlation coefficients shows that we obtain a better forecast. For the unfiltered data of Fig. 4 we obtained R=0.354, and for Fig. 5a (upper plot) we obtain R=0.367. For the filtered data of Fig. 3 we obtained R=0.522, and for Fig. 5b (lower plot) we obtain R=0.541. The obtained results can be regarded as quite encouraging for practical use of the proposed method of correcting the forecast parameter $p_{1}$.

We will also demonstrate the capabilities of the magnetic field forecast using the example of its calculation for the considered time interval (Fig. 6).

\begin{figure}[t]
\centering\includegraphics[width=\textwidth]{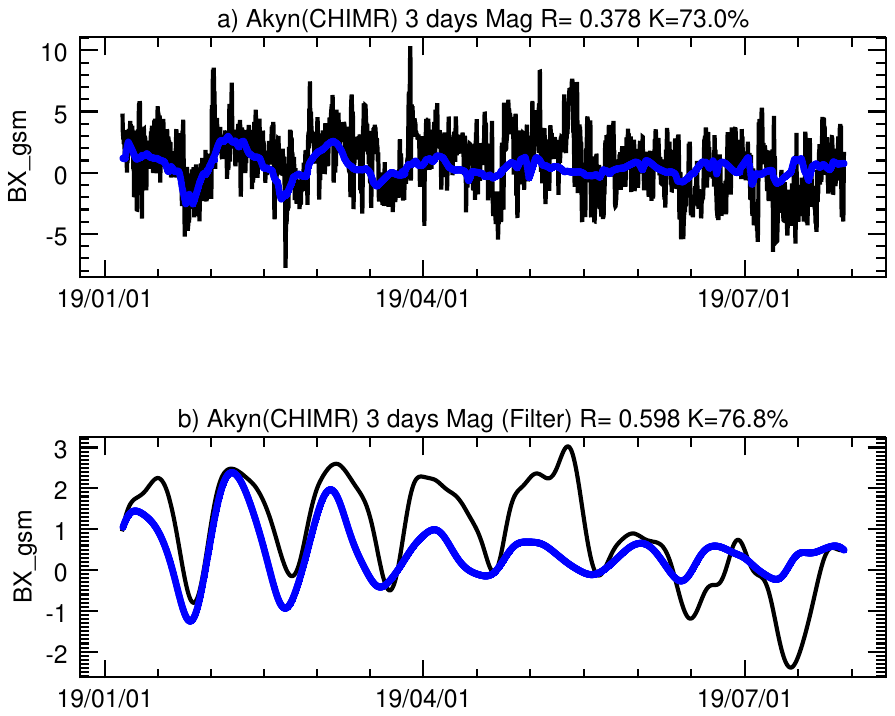}
\caption{Forecast time profiles of the calculated magnetic field x100 (blue) and observed (ACE, black) magnetic field, Pearson characteristics from top to bottom - unfiltered R=0.378, K=73.0\%; filtered R=0.598, sign agreement percentage K=76.8\%.}
\end{figure}

The magnetic field at the photosphere was prescribed in conditional units - with modulus 1, so at the Earth's orbit the calculated magnetic field values are multiplied by a coefficient tuned for the closest match to the observed $\left(Bx\right)_{gsm }$( the suitable coefficient value turned out to be -100). The correlation coefficients for unfiltered and filtered data give quite satisfactory values: unfiltered - R=0.378, filtered - R=0.598. The magnetic field sign agreement percentage K: unfiltered data - K=73.0\%, filtered - K=76.8\%.

\section{Conclusion}

A new approach to the WSA forecast is proposed, based on using observed coronal hole data, instead of photospheric magnetic field data, as input data for calculating the forecast characteristics of the solar wind at the Earth's orbit. The advantage of this approach that can be expected in forecasting is that it ensures a good correspondence between observed and PFSS-computed coronal holes. The testing of the new method in the present work on coronal hole data CHLOC for the 2019 solar activity minimum period demonstrated better forecast results than those obtained from magnetic data. This allows the coronal hole data forecast method to be regarded as quite promising and possibly competitive with the traditional method WSA.

The results of testing the new method also provide information for assessing the reliability of the CHLOC. Despite the existing questions about the quality of correspondence of the CHIMERA-algorithm-computed data CHLOC to real coronal holes, the application of the new approach showed that they compete quite effectively with traditional photospheric magnetograms as data for forecasting solar wind characteristics - as noted above, for the considered time interval all quantitative indicators of the forecast based on the CHLOC data are better than the analogous ones using traditional magnetograms.

A circumstance deserving separate discussion is that the calculations for the selected time interval, corresponding to the 2019 solar activity minimum, demonstrated the presence of the excess of the calculated solar wind speed over the observed one, typical for periods of solar activity minima, even when using the CHLOC. This circumstance refutes the hypothesis put forward in the paper by Wang \& Sheeley (2025) that an artificial overestimation of coronal hole areas derived from photospheric magnetograms is the cause of the inflated calculated solar wind speed, since no area excess should occur when the forecast data source is only observed coronal hole data (CHLOC in the present work) - unless, of course, the data used, for some implausible reason, also overestimate the areas of real coronal holes precisely during the solar activity minimum.

To eliminate the effect of the predicted solar wind speed excess, this paper proposes and tests a method of automatic adaptation of one of the parameters linking the intermediate wind speed with the magnetic field at the source surface, used in the forecast model WSA. The calculations showed that this method fully merits application, since its use leads not only to eliminating the underestimation of the solar wind speed, but also to improving the correlation characteristics obtained in comparing the computed solar wind parameters with the observed ones.

We also note that the results of the work provide insight into the character and nature of the magnetic field in coronal holes. The photospheric magnetic field model proposed in the work is a magnetic structure in which the magnetic field outside coronal holes is absent, and in coronal holes it is a uniform radial field. The model, at first sight, seems very crude - yet it yields better forecast results than models based on magnetograms that reflect the photospheric magnetic field in detail. Explaining this fact may allow us to better understand the nature of coronal holes and the solar wind emerging from them.

\nocite{*}
\bibliographystyle{spbasic}
\bibliography{refs}
\end{document}